# Tunable Band Gap and Spin Transport in Heterogeneous Armchair Nanotubes through Rashba Spin-Orbit Coupling

Hao-Ru Wu, Hong-Yi Chen, Jhih-Shih You and Yiing-Rei Chen[*]

*Department of Physics, National Taiwan Normal University, Taipei, 116, Taiwan*

In this article, we investigate the interplay between the interface geometry and the spin transport in our heterogeneous carbon nanotube (CNT) system, where the tubes are composed of two panels, one with and one without the interaction of Rashba spin-orbit coupling (RSOC), jointed by lengthwise boundaries along the axis. We find that the geometry of the pristine-RSOC interfaces strongly modifies the low-energy band structure, leading to a geometry-driven transition between metallic and semiconducting behavior and, consequently, pronounced changes in the spin-polarized transport properties. Our result provides interesting insights into the general principles of low-energy band engineering and possible route on designing tunable spintronic devices in graphene-based systems.

## I. INTRODUCTION

Carbon nanotubes (CNTs) are promising candidates for spintronic applications owing to their long spin relaxation and coherence times. For device applications, the band gap is a key parameter because it governs the available transport channels, spin polarization, and charge conduction. The metallic or semiconducting behaviors of CNTs are strongly governed by chirality [1, 2], in other words, the lattice geometry. As a consequence, band-gap engineering often involves permanent geometric structure modification [3, 4], which limit the flexibility of device design for CNTs. Therefore, achieving tunable electronic behavior in CNTs while preserving their chirality and geometric structure remains an important challenge with significant implication for nanoscale spintronic technologies.

CNTs are one-dimensional nanostructures formed by rolling a graphene sheet into a seamless cylindrical tube. Their electronic band structures are strongly governed by chirality, which is characterized by the chiral indices $(n, m)$. For instance, zigzag CNTs $(n, 0)$ can be either semiconducting or metallic $\big(0 \ (\text{mod } 3)\big)$, whereas armchair CNTs $(n, n)$ are always metallic. In contrast to modifying the chirality, spin-orbit coupling (SOC) effect offers a more tunable route to modify the band structure without changing the lattice geometry. In particular, Rashba SOC (RSOC), which arises from inversion-symmetry breaking in proximity-induced systems, can be enhanced and controlled through orbital hybridization [5], substrate engineering [6-8], and adatom deposition [9, 10]. Notably, RSOC has been shown to open band gaps in graphene-like materials [11–13], as it lifts spin degeneracy and splits the originally degenerate bands.

In this work, we propose a heterogeneous CNT that consists of two cylindrical shells of different environments. One shell (or panel) remains pristine, while the other experiences a uniform and tunable RSOC. By varying the relative sizes of the pristine and RSOC-covered regions, different RSOC–pristine interface geometry can be formed, allowing us to systematically investigate how the interface geometry affects the resulting electronic states. The heterogeneous CNTs considered here are characterized by the chiral indices $(n, n)$. Owing to their armchair bonding arrangement along the cross-sectional rims, these CNTs remain metallic in both the pristine limit and the uniformly RSOC-covered limit [14, 15].

In heterogeneous cases, various effects concerning the interface or boundary between RSOC and non-RSOC materials naturally draw much attention [16–20]. In some cases, interface phenomena can be understood from the perspective of topological classification, where the number of symmetry-protected edge states is determined by the topological invariance via the bulk–edge correspondence. However, in some cases, the perspective from topological classification is insensitive to the microscopic details of the interface geometry and how these subtle variations affect the electronic states, and therefore couldn't capture or fully explain all arising phenomena therein [21].

In this article we first show the electronic structures of our heterogeneous CNTs in the vicinity of the Fermi energy ( $E_F \equiv 0$ ), where transport properties are primarily determined. The comparison we make in these aspects, between homogeneous CNTs and our various heterogeneous CNTs, reveals how interface geometry affects the electronic properties of these low-energy states, and leads us to the insight into the electrically tunable spin-dependent transport in quasi-one-dimensional carbon nanostructures. This paper is organized as follows. In Sec. II, we formulate the heterogeneous CNT and explain why interface geometry affect low-energy band structure. In Sec. III and Sec. IV, we discuss the numerical results by three different interface conditions in band gap and spin transport. Finally, we conclude in Sec. V.

[*] yrchen@phy.ntnu.edu.tw

## II. CARBON NANOTUBE: MODEL

The RSOC-induced heterogeneous armchair CNT system considered in this work is formulated by the Hamiltonian

$$\mathcal{H} = \mathcal{H}_0 + \mathcal{H}_R, \tag{1}$$

where $\mathcal{H}_0$ describes the usual nearest-neighbor $(pp\pi)$ hopping network in graphene and applies to the entire system, and $\mathcal{H}_R$ describes the RSOC mechanism that applies only to one cylindrical panel of the tube.

An armchair CNT $(n, n)$ can be viewed as stacked-up crosswise armchair rings. These armchair rings each contains $4n$ carbon atom sites, and serves as the unit cell of the $(n, n)$ CNT's quasi-one-dimensional structure along the tube axis. With notations inherited from the analysis of graphene's bipartite lattice structure, the Hamiltonian of such a CNT is well-described in the basis of $2 \times 4n$ Bloch states:

$$|m, A(B), \alpha\rangle = \sum_{\ell=-\infty}^{\infty} e^{ik\ell a} |\ell, m, A(B), \alpha\rangle, \tag{2}$$

where $\ell$ labels all the armchair rings the summation goes over, and $k$ the wave number in the tube's axial direction $\hat{z}$. For each local radial $p$ orbital, $m = 1,2, \ldots ,2n$ labels the pair $(A, B)$ within each ring, $A$(or $B$) labels the atom within each pair, and $\alpha$ labels the spin. For simplicity, in this article we use $a \equiv 1$ to define the lattice constant and therefore the Brillouin zone $k \in [-\pi, \pi]$, and use $N \equiv 2n$ as a reminder for the number of pairs in each armchair ring. With only nearest-neighbor $(pp\pi)$ hopping included and naturally used to scale all energy values in this discussion [22], the first part $\mathcal{H}_0$ can be written as [23, 24]:

$$\mathcal{H}_0(k) = \sum_{m=1}^{N} \sum_{\alpha=\uparrow,\downarrow} \left( v_m c_{m,A\alpha}^{\dagger} c_{m,B\alpha} + w c_{m,B\alpha}^{\dagger} c_{m+1,A\alpha} \right) + h.c. \tag{3}$$

where $v_m = t_0(1 + e^{-(-1)^m ik})$, $w = t_0$, and the tube's boundary condition $|N + 1, A(B), \alpha\rangle = |1, A(B), \alpha\rangle$ is applied.

Note that in the current study, the heterogeneity is engineered by having the RSOC affect not the entire tube, but only a panel of cylindrical shell, whose border with the other panel, which remains pristine, can be fine-tuned by adjusting the position of the RSOC-inducing substrate that underlies the tube. The interface between the two panels contains two borderlines along the tube, both can be either bearded or zigzag. Peculiarly, the three types of borderline configurations (zigzag-zigzag, zigzag-bearded, and bearded-bearded, as illustrated in Fig. 1) we naturally adopt to categorize the heterogeneous CNTs, happen to reveal their distinct signature electronic properties.

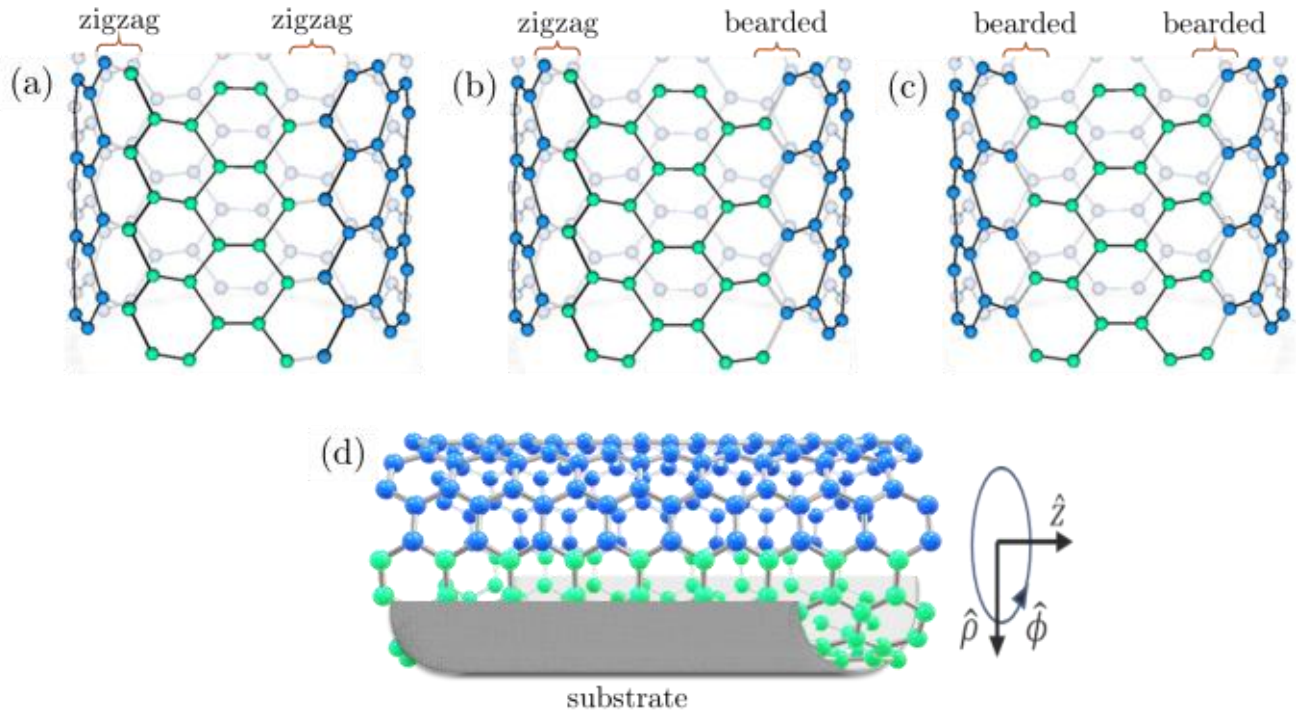

FIG. 1. (Color online) Composed of a bundle of 14 lengthwise zigzag chains, a $(7, 7)$ CNT has $N = 14$ $(A, B)$-pairs in one unit cell of a crosswise ring. The three different types of borderline configurations, (a) zigzag-zigzag, (b) zigzag-bearded and (c) bearded-bearded, are illustrated here with $M = 3$ (the RSOC panel in the above zigzag-bearded case covers $M + 0.5 = 3.5$ $(A, B)$-pairs), and the RSOC panel in each case is shown with green atom sites. (d) A side view of the CNT's heterogeneous structure. The RSOC induced by the underlying substrate applies only in the substrate-covered region, and different RSOC–pristine interface configurations can be manipulated by shifting the substrate's position around the CNT circumference.

In the Rashba Hamiltonian [25]

$$\mathcal{H}_R(k) = \sum_{\xi} \left( v_{\xi}^{+} c_{\xi,A\uparrow}^{\dagger} c_{\xi,B\downarrow} + v_{\xi}^{-} c_{\xi,B\uparrow}^{\dagger} c_{\xi,A\downarrow} \right) + \sum_{\eta} \left( w^{+} c_{\eta,B\uparrow}^{\dagger} c_{\eta+1,A\downarrow} + w^{-} c_{\eta+1,A\uparrow}^{\dagger} c_{\eta,B\downarrow} \right) + \text{h.c.}, \tag{4}$$

$v^{\pm}$ is the RSOC hopping along the wiggling lines of zigzag bonds, and $w^{\pm}$ is the other RSOC hopping, along

inter-zigzag-line bonds. Labeled by $(A,B)$-pair indices $\xi$ and $\eta$,

$$v_\xi^+ = \lambda_R \left[ e^{(-1)^\xi i2\pi/3} + e^{-(-1)^\xi i(k+2\pi/3)} \right], \tag{5}$$

$$v_\xi^- = \lambda_R \left[ e^{-(-1)^\xi i\pi/3} + e^{(-1)^\xi i(k+\pi/3)} \right], \tag{6}$$

$$w^\pm = \mp\lambda_R. \tag{7}$$

The RSOC panel and the pristine panel are complementary parts of the tube, whose territories are defined by the ranges of $\xi$ and $\eta$:

$$\xi \in [1,M], \eta \in [1,M-1] \ (\text{zigzag} - \text{zigzag}) \tag{8}$$

$$\xi \in [1,M], \eta \in [1,M] \ (\text{zigzag} - \text{bearded}) \tag{9}$$

$$\xi \in [2,M], \eta \in [1,M] \ (\text{bearded} - \text{bearded}) \tag{10}$$

In all cases illustrated in this paper, the two heterogeneous and complementary panels are set to occupy approximately equal spans, i.e. for a $(n,n)$ CNT, $M = N/2 = n$.

## III. BAND STRUCTURE

For all three borderline configurations, the results shown in Fig.2 display their major band features in the frontier zone near $E_F$, using a reasonable common Rashba strength $\lambda_R = 0.3t_0$. In the presence of RSOC, the lowest conduction band and the highest valence band become parabolic near $K$ and $K'$, in contrast to pristine armchair CNT's linear crossing bands (labels $K$ and $K'$ are inherited from Dirac points of graphene's Brillouin zone). For the zigzag-zigzag configuration (Fig. 2(a)), near $E_F$ at either $K$ or $K'$, the two frontier bands cross at two points that sit by the sides of the original Dirac point, and these two points' wave-vector separation $\Delta K_D$ enlarges as $\lambda_R$ increases. For the zigzag-bearded configuration (Fig. 2(b)), the bands appear as two parabolae whose extrema touch at the Dirac point, forming a flat segment that scales with $\lambda_R$ and maps to an enhanced zero-energy density of states (DOS). As for the bearded-bearded configuration (Fig. 2(c)), at each Dirac point a gap is opened, scaling with the Rashba strength $\lambda_R$.

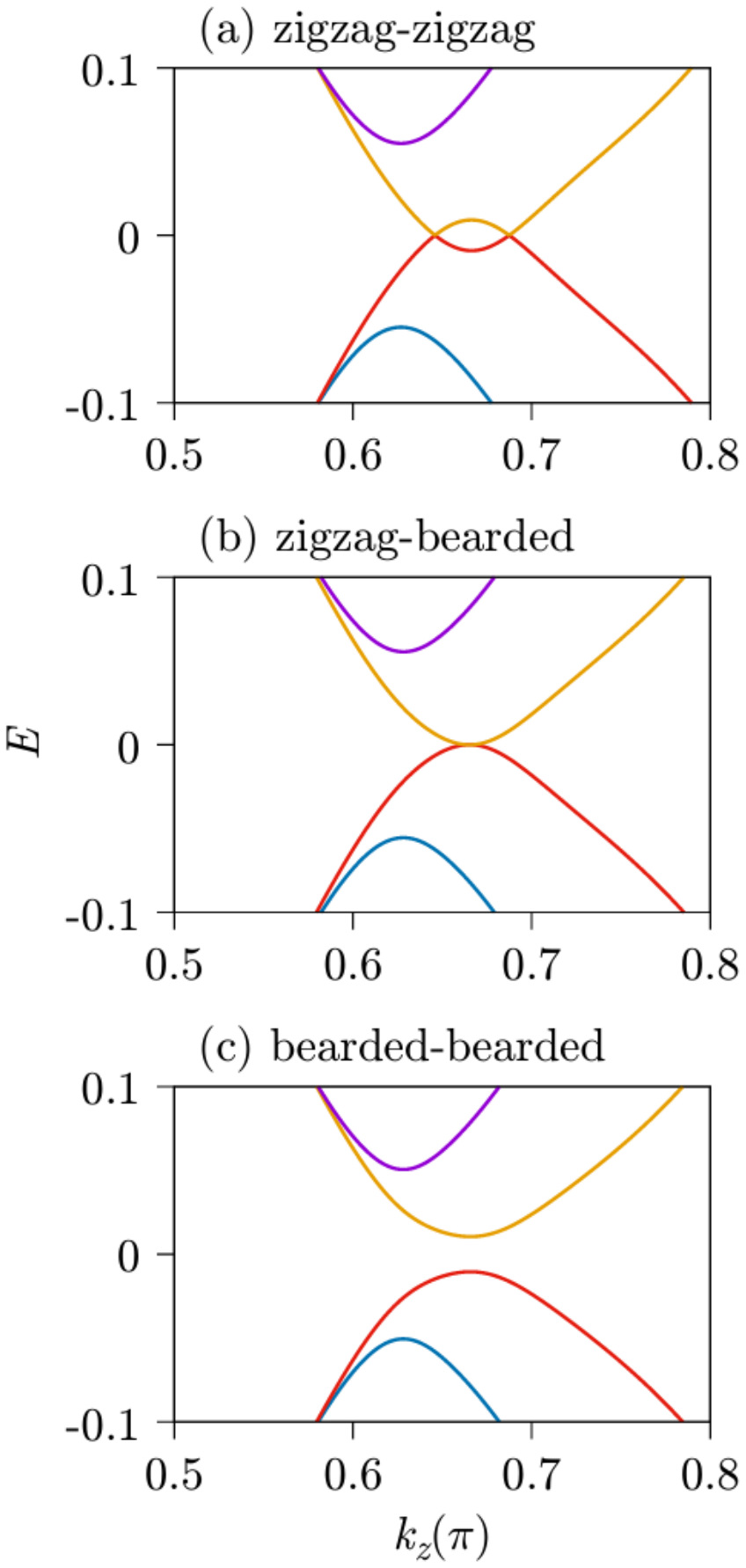

FIG. 2. (Color online) The band structures of heterogeneous $(15,15)$ CNT of borderline configuration (a) zigzag-zigzag, (b) zigzag-bearded and (c) bearded-bearded. The RSOC strength is $\lambda_R = 0.3t_0$, and $M = 15$ is considered so that the pristine shell and the RSOC shell take almost equal halves of the tube. In (a), the separation of the frontier bands' two crossing points is $\Delta K_D = 0.041\pi$. In (c), the energy gap is $\Delta E_{\text{gap}} = 0.021t_0$.

Our study confirms that the distinct low-energy band behaviors are indeed signature features for the three borderline configurations, meaning in general even the $\lambda_R$-dependence of these features holds, for all $M$ numbers. (Note that extreme cases of $M$'s, where either one panel almost vanishes, reasonablly should not be included.)

An effective low-energy model well-describes the mechanism in the frontier zone,

$$H_{\text{eff}}(q) = v_F q\tau_x\sigma_0 + \alpha\tau_x\sigma_x - \beta\tau_y\sigma_y, \tag{11}$$

where $q = k - K$ (or $q = k - K'$) is the argument of the expansion in the vicinity of $K$ (or $K'$), while $\tau$ and $\sigma$ denote the Pauli matrices in the sublattice subspace and spin subspace, respectively. The Fermi velocity appears as $v_F = \sqrt{3}t_0/2$, and in the definitions

$$\alpha = \frac{3\lambda_R}{2N} L_\xi, \;\; \beta = \frac{\lambda_R}{2N}\left(L_\xi + 2L_\eta\right), \tag{12}$$

$L_\xi$ and $L_\eta$ denote the total counts in the ranges of $(A,B)$-pair indices $\xi$ and $\eta$, as regulated in Eq. (8-10). In this low-energy model, the three borderline configuration types can be neatly characterized by the number $L_\xi - L_\eta$, namely, $L_\xi - L_\eta = 1$, $0$, and $-1$ for the zigzag–zigzag type, zigzag-bearded type and bearded–bearded type, respectively. The detailed derivation of the effective low-energy model is given in Appendix A.

In the picture illustrated by this low-energy model, around either $K$ or $K'$, the two bands closest to $E_F$ appear in a simpler form

$$E_\pm(q) = \pm\left[\sqrt{v_F^2 q^2 + \beta^2} - \alpha\right], \tag{13}$$

which helps depicting individual features of the three different configuration types. For the zigzag–zigzag type, $L_\xi - L_\eta = 1$ and $\alpha > \beta$. The two frontier bands cross twice, at $q_\pm$, whose separation $\Delta K_D$ scales with $\lambda_R$

$$q_\pm = \pm\frac{\sqrt{\alpha^2 - \beta^2}}{v_F}, \qquad E_\pm(q_\pm) = 0, \tag{14}$$

$$\Delta K_D = q_+ - q_- = 2\frac{\lambda_R}{N v_F}\sqrt{3M - 1}. \tag{15}$$

The zigzag–bearded type has $L_\xi - L_\eta = 0$ and $\alpha = \beta$, hence the two quadratic bands touch at $q = 0$, and

$$E_\pm(q) \simeq \pm\frac{N v_F^2}{3\lambda_R M} q^2. \tag{16}$$

Note that within this type, the extreme case of borderline configuration $L_\xi = L_\eta = N$ is actually the fully Rashba nanotube, whose low-energy Hamiltonian takes the same form as that of two-dimensional graphene with RSOC [26].

For the bearded–bearded type, $L_\xi - L_\eta = -1$ and $\alpha < \beta$, which gives to zero-energy solution. The gap size is $\Delta E_{\text{gap}} = 2\frac{\lambda_R}{N}$ and scales with $\lambda_R$.

As the tube size $n$ increases, the bands crowding up to become more packed, the secondary conduction band lowers down to approach the first conduction band, and even intersect with it beyond certain value of $n$. Same things happen from below $E_F$, between the highest two valence bands. It turns out that as these crossings modify the overall band ordering, the distinct low-energy features that characterize the configuration types, as described in Fig. 2, are no longer preserved.

The phase diagram in Fig. 3 illustrates the condition in which the low-energy bands undergo band reordering, and reflects the competition between two energy scales, i.e., the energy spacing between neighboring subbands of CNT that scales as $1/n$, and the Rashba-induced energy shift that scales as $\lambda_R M/n$, as revealed by the low-energy model.

Band reordering occurs when these two energy scales become comparable, and indeed the phase boundary follows the relation $\lambda_R M = \text{const.}$. In the following sections, we shall restrict our discussion to the lower-left corner of the phase diagram, which corresponds to either weak RSOC strength or armchair CNT's of small $n$'s. In this regime, the above-mentioned borderline configuration types and their individual low-energy band features, which our classification is based on, remain valid.

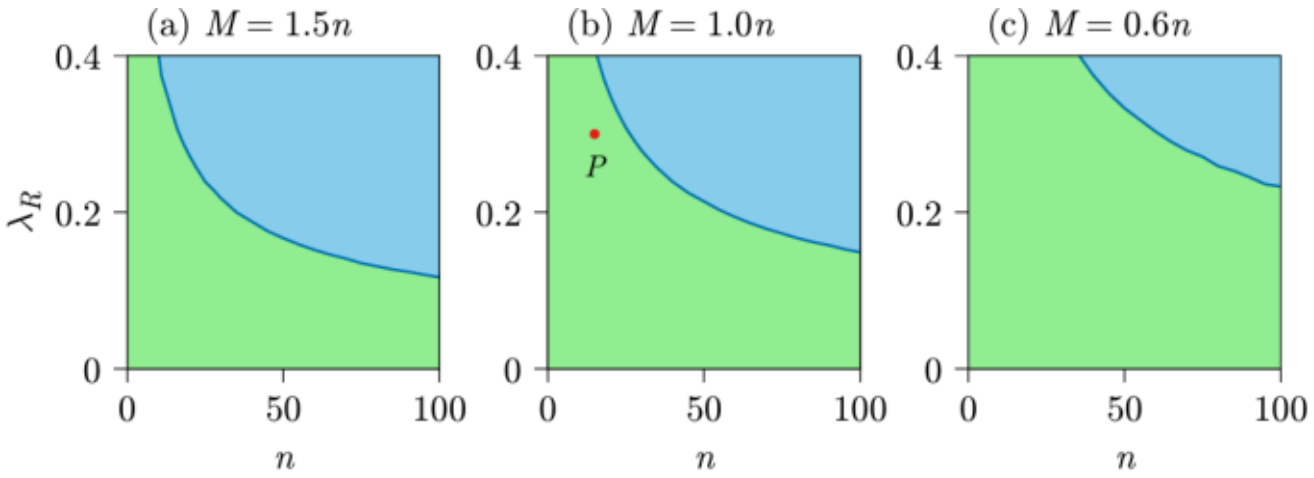

FIG. 3. (Color online) The phase diagram for (a) $M = 1.5n$, (b) $M = n$ and (c) $M = 0.6n$, where $M$ denotes the size of the RSOC cylindrical panel. In the lower-left (green) region, the heterogeneous CNTs are properly sorted into three categories, well presenting the correspondence between the borderline configuration types and their individual frontier band features, as described in Fig.2. Point $P = (15, 0.3)$ indicates the parameters $(n, \lambda_R)$ used in Fig. 2 (a)-(c). In the upper-right (blue) region, however, the secondary conduction (secondary valence) band approaches $E_F$ further to exceed the primary conduction (primary valence) band, and reordering occurs. The boundary between the two phases follows the relation $\lambda_R M = \text{const.}$.

## IV. SPIN CURRENT & CONDUCTANCE

Following the thread of low-energy model that well summarizes the distinct frontier band features exhibited by the three types of heterogeneous CNTs, we go further and look into the spin current profiles displayed therein. Note that the external electric field considered in this article is along the radial direction $\hat{\rho}$, and hence the local Zeeman axis due to Rashba coupling is along the azimuthal direction $\hat{\phi}$ [27].

### A. Spin Current

The $\hat{\phi}$-polarization component of spin current that flows along $\hat{z}$, i.e., the tube axis, can be written as [28, 18]

$$\hat{j}_{s,\phi} = \frac{1}{2}\{\hat{v}, \hat{S}_{\phi}\}, \tag{17}$$

where $\hat{v} = \hbar^{-1}\partial H/\partial k$ is the velocity operator along the tube axis, and $\hat{S}_{\phi} = (\hbar/2)\sigma_x$ is the $\hat{\phi}$-component spin operator. It is noticeable that within the low-energy model we just introduced, this component $\hat{j}_{s,\phi}$ takes over the full norm of spin current and is a good quantum number for all $M$, since it can be shown that $\hat{v} \propto \tau_x$ and $\hat{S}_{\phi} \propto \sigma_x$ give $[H_{\text{eff}}, \hat{j}_{s,\phi}] = 0$ (see Appendix A for details). In our original lattice model, although the symmetry is not quite the case like the low-energy model where the spin-current eigenvalues $j_{s,\phi} = \pm v_F/2$ is independent of $k$ and could be used to label the frontier bands and so on, the actual numerical results show only little deviation from those of the low-energy model (see Fig.4), and therefore provide the approval for the following observations.

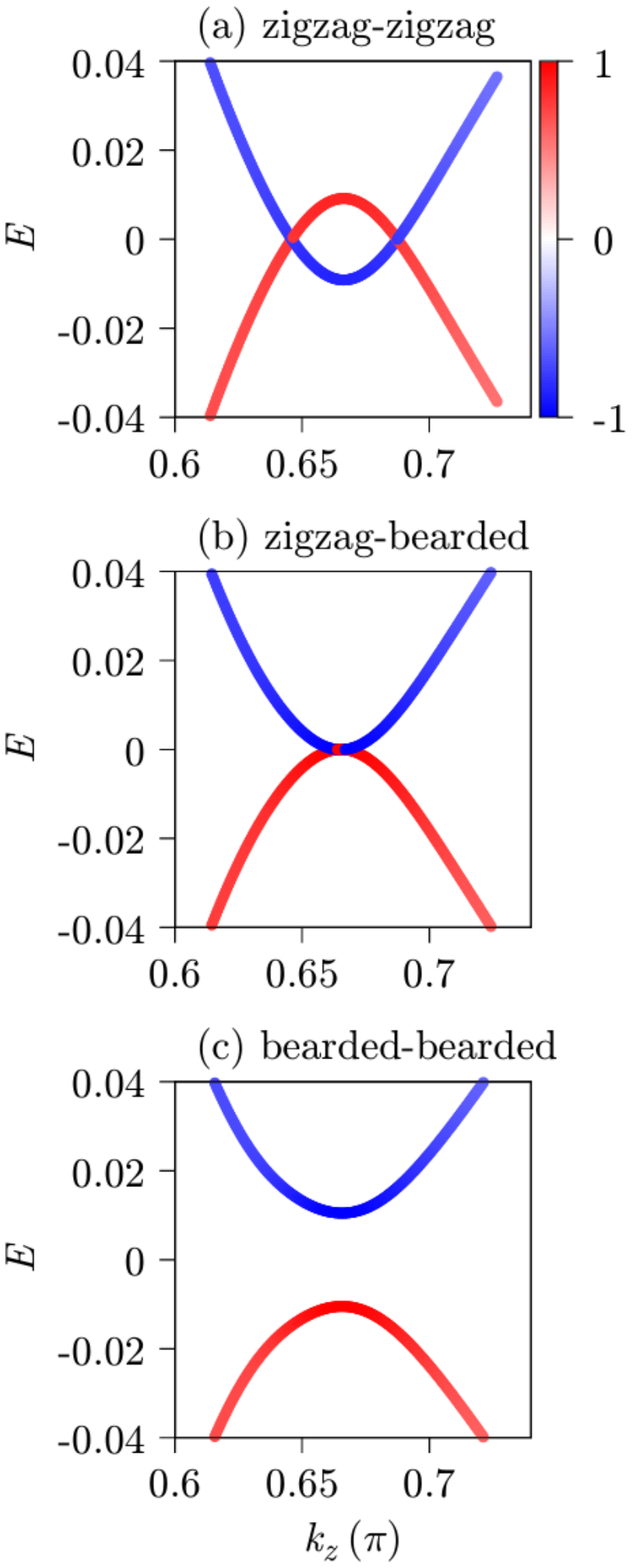

FIG. 4. (a)-(c) The spin current component $\hat{j}_{s,\phi}$ for the zigzag-zigzag, zigzag-bearded and bearded-bearded types of heterogeneous $(15,15)$ CNT with $\lambda_R = 0.3$ and $M = 15$, shown in the color scale as fraction of $v_F/2$, the low-energy model norm of $\hat{j}_{s,\phi}$.

In the low-energy model, the energy-resolved spin current component $\hat{j}_{s,\phi}$ can be expressed as

$$j_{s,\phi}(E) = \frac{v_F}{2}\sum_{b} \text{sgn}(j^b_{s,\phi})\, \rho_b(E), \tag{18}$$

where $b$ is the band index that labels $j^b_{s,\phi}$ the eigenvalue of $\hat{j}_{s,\phi}$, and $\rho_b(E) = \int \frac{dk}{2\pi}\delta(E - E_b(k))$ the density of states (DOS). Note that for all the heterogeneous CNTs considered in this article, the $j^b_{s,\phi}$ components of the two frontier bands carry opposite signs. For the zigzag–zigzag type, these two bands cross at two points that sit by the sides of $q = 0$, and reach their $q = 0$ extrema that give the DOS peaks, at $E > E_F$ and $E < E_F$ separately, rendering one positive $\hat{j}_{s,\phi}$ peak above and one negative $\hat{j}_{s,\phi}$ peak below $E_F$. For the zigzag–bearded type, these two bands touch at $E_F$, where their extrema meet, yet the opposite spin-current contributions cancel exactly, giving zero net spin current at $E_F$. The bearded–bearded type has a gap where naturally no spin current appears, and the pronounced peaks occur at the band extrema that define the gap.

## B. Spin Conductance

Consider taking a finite length of the heterogeneous CNTs studied in this article, as a device, and connect it to two electrodes, or leads, both composed of semi-infinite pristine CNT of the device's same chirality. Such a structure is in fact equivalent to having an infinite CNT turned heterogeneous only in the middle segment, and is meant to reflect in its conductance the dependence on the segment's borderline configuration type, as well as the finite (segment) size effect.

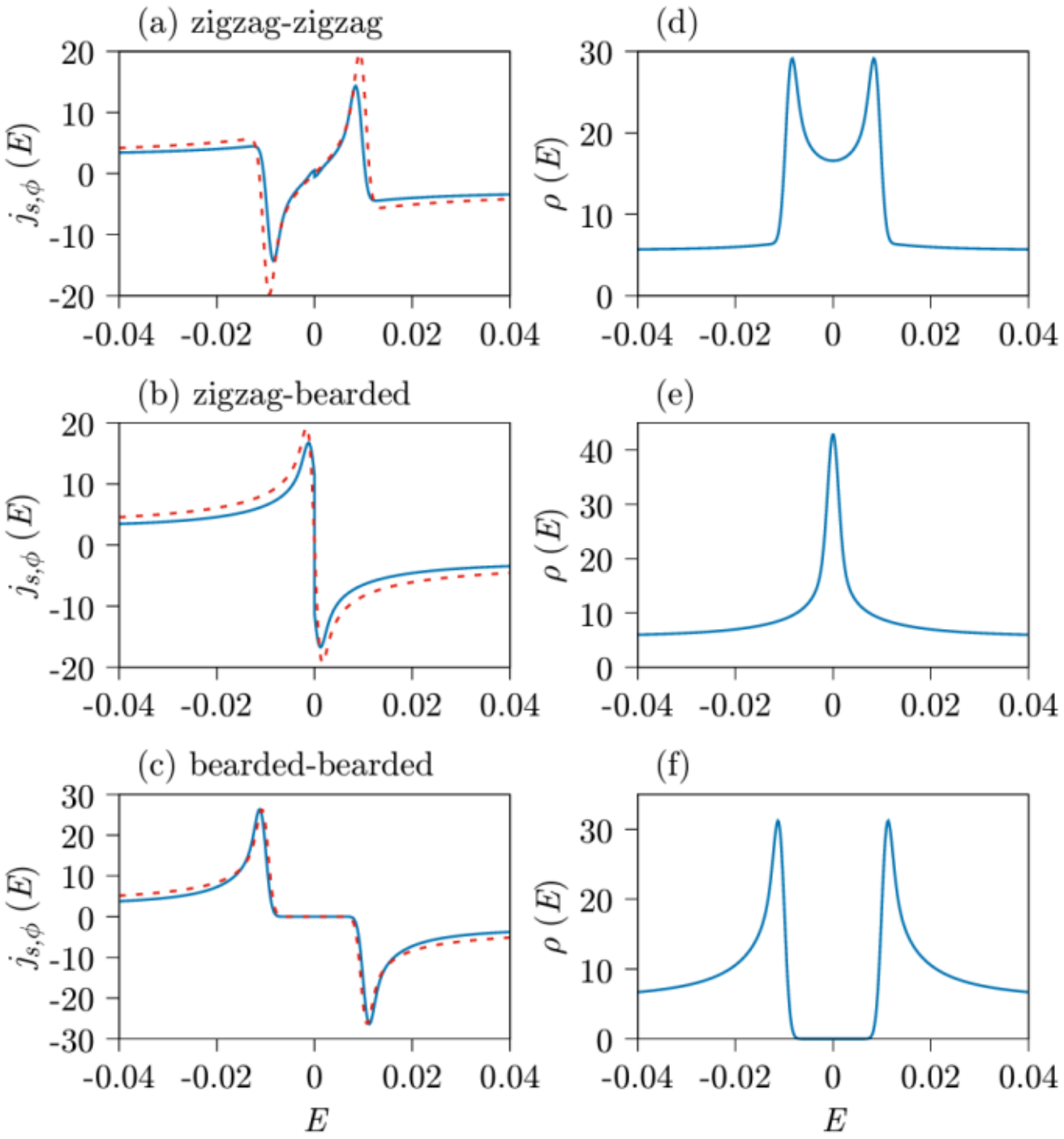

FIG. 5. (a)-(c) The spin current component $\hat{j}_{s,\phi}$ from lattice (solid line) and effective low-energy model (dashed line) for the zigzag-zigzag, zigzag-bearded and bearded-bearded type heterogeneous $(15,15)$ CNT with $\lambda_R = 0.3$ ($M = 15$). (d)-(f) The corresponding DOS plots for the three types of heterogeneous CNT.

The spin-resolved conductance is defined as:

$$G_{\sigma_i\sigma_i'} = \frac{2e^2}{h} T_{\sigma_i\sigma_i'}(E), \tag{19}$$

where $T_{\sigma_i\sigma_i'}(E)$ denotes the spin-resolved electronic transmission along the tube axis from an incoming spin state $\sigma_i$ to an outgoing spin state $\sigma_i'$, with $\sigma_i, \sigma_i' = \uparrow, \downarrow$ (Again, we use the RSOC-picked direction $\hat{\phi}$ to serve as the principal axis of spin-polarization.) The transmission function can be evaluated via the Green's function method [29, 14], and is therefore given by

$$T_{\sigma_i\sigma_i'}(E) = \mathrm{Tr}\left[\Gamma_L^{\sigma_i}(E) G_{\mathrm{eff}}^{\sigma_i\sigma_i'}(E) \Gamma_R^{\sigma_i'}(E) G_{\mathrm{eff}}^{\sigma_i'\sigma_i}(E)^\dagger\right], \tag{20}$$

where $G_{\mathrm{eff}}^{\sigma_i\sigma_i'}(E)$ is the spin-projected effective Green's function, and in the expression of spectral density $\Gamma_{L(R)}(E) = i\left[\Sigma_{L(R)}(E) - \Sigma_{L(R)}^\dagger(E)\right]$, $\Sigma_{L(R)}$ denotes the self-energy of the left (right) lead, obtained through an iterative scheme (see Appendix B for details).

The results displayed in Fig.6 are from calculations with our lattice model, using a device of finite heterogeneous CNT that is $50$-unit-cell long. As shown, the spin-resolved conductance is dominated by the spin-conserving channels, $G_{\uparrow\uparrow}$ and $G_{\downarrow\downarrow}$, whereas the spin-flip channels, $G_{\uparrow\downarrow}$ and $G_{\downarrow\uparrow}$, remain relatively weak.

The features of spin-dependent conductance in such a device should be understood as a deduction from the spin-current characteristics of the corresponding infinite CNT, the size effect of the device, and the bands of the pristine CNT leads. Knowing that in the limit of infinite tube, the frontier bands touch at $K$ and $K'$ in the case of the zigzag–bearded type, and are well separated by a gap for the bearded–bearded type, one can see, for these two borderline configuration types, how the contribution to $G_{\uparrow\uparrow}$ $(E < E_F)$ and $G_{\downarrow\downarrow}$ $(E > E_F)$ are obviously from the $\hat{j}_{s,\phi} = +1$ band and $j_{s,\phi} = -1$ band, separately.

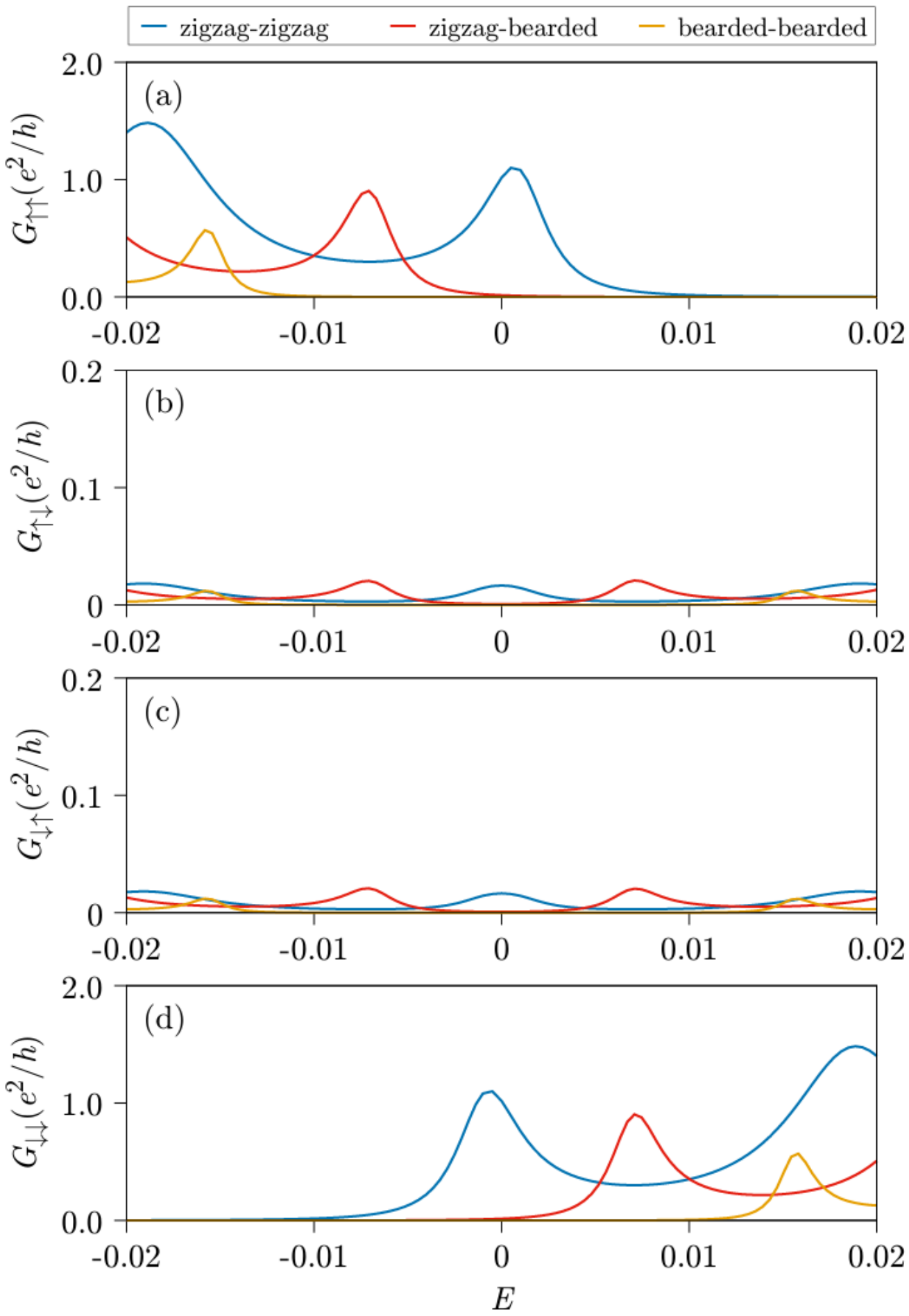

FIG. 6. (Color online) The spin-resolved conductance $G_{\uparrow\uparrow}$, $G_{\uparrow\downarrow}$, $G_{\downarrow\uparrow}$ and $G_{\downarrow\downarrow}$ of the zigzag-zigzag (blue), zigzag-bearded (red) and bearded-bearded (yellow) types of heterogeneous $(15,15)$ CNT with $\lambda_R = 0.3$. In each case, the device contains 50 unit cells, and both leads are semi-infinite.

The spin-polarization conductance is defined by [14, 15]

$$P_\phi(E) = G_{\uparrow\uparrow} - G_{\uparrow\downarrow} + G_{\downarrow\uparrow} - G_{\downarrow\downarrow}, \tag{21}$$

where the ↑-sign stands for the chosen direction $\hat{\phi}$ which the spins are projected to. Take special note to the zigzag–zigzag type conductance. The positively polarized peak in the low-energy $E > E_F$ region, and the negatively polarized peak in the low-energy $E < E_F$ region, are features due to the band-crossing that is unique to the zigzag–zigzag type.

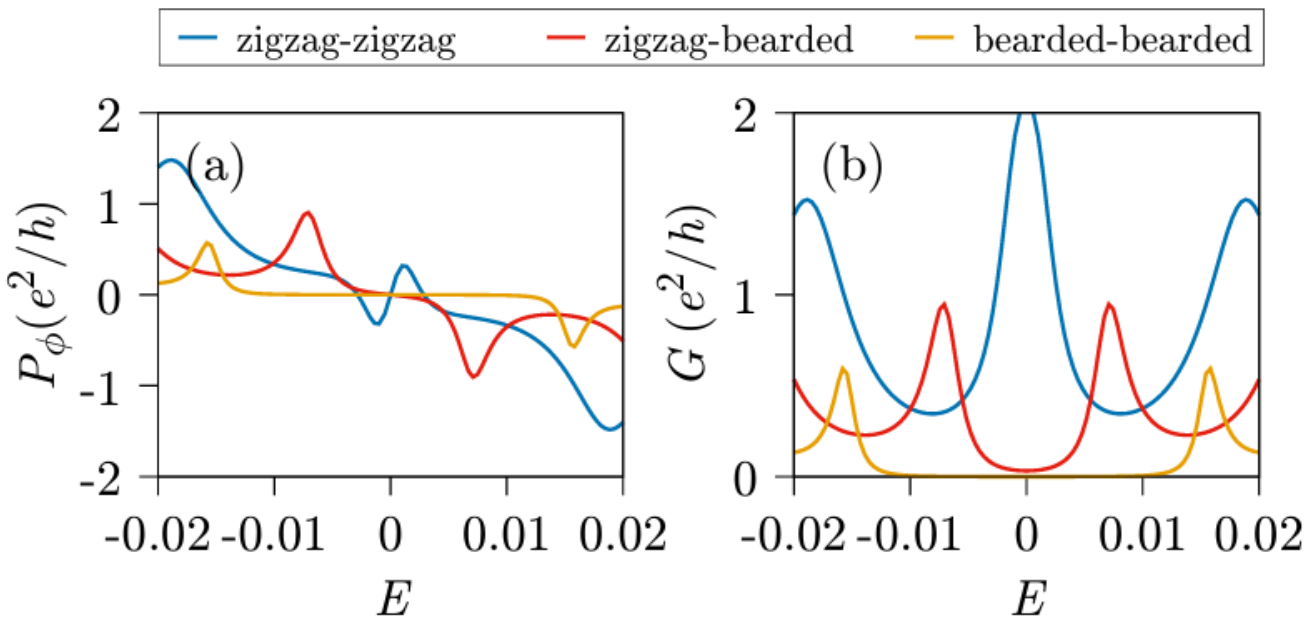

FIG. 7. (a) Spin polarization conductance $P_\phi(E) = G_{\uparrow\uparrow} - G_{\uparrow\downarrow} + G_{\downarrow\uparrow} - G_{\downarrow\downarrow}$ and (b) Total conductance $G(E) = \sum_{\sigma,\sigma'} G_{\sigma\sigma'}(E)$ of zigzag-zigzag, zigzag-bearded and bearded-bearded type heterogeneous $(15,15)$ CNT with $\lambda_R = 0.3$. In each case, the device contains 50 unit cells, and both leads are semi-infinite.

## V. CONCLUSION

In this work, through our study on a heterogeneous armchair CNT system, the interrelation is uncovered between the infinite tube's interface geometry, and its low-energy band property. Observation on the results from our original lattice model shows that the three interface types, namely zigzag–zigzag, zigzag–bearded, and bearded–bearded, are naturally adopted to classify the borderline configurations, in the sense that these three types exhibit distinct low-energy band features, in addition to their unmistakable interface morphology. A low-energy model is then introduced to give a simple and clear picture for the mathematical structure of these features in the frontier zone, i.e., the band-crossing of the zigzag–zigzag type, the band touching of the zigzag–bearded type, and the gap of the bearded–bearded type.

Guided by the low-energy model, where $\hat{j}_{s,\phi}$ is a good quantum number, we pointed out that the bands are strongly characterized by this spin current component. For the zigzag–zigzag configuration, a pronounced spin-current peak polarized along the azimuthal $+\hat{\phi}$ direction appears in the positive-energy region, which is absent in the other two configurations. For the zigzag–bearded nanotube, the spin-current peak in the positive low-energy region is polarized along the $-\hat{\phi}$ direction, while the conductance at zero energy is strongly suppressed. For the bearded–bearded configuration, the spin current vanishes around the Fermi level due to the finite band gap, and a pronounced conductance peak polarized along the $-\hat{\phi}$ direction appears near the band edge.

The distinct electronic characteristics associated with different boundary configurations, particularly in the low-energy band structure, provide insight into general principles for band engineering and spin-transport control through RSOC and interface design in graphene-based systems. Our results offer an alternative route for tuning the band gap of CNTs without modifying their overall structural geometry. Moreover, the distinct transport behavior associated with boundary configurations suggest that spin-dependent transport measurements can be used to identify the underlying interface geometry in heterogeneous nanotube structures.

## ACKNOWLEDGMENTS

The authors would like to thank “Higher Education Sprout Project” of National Taiwan Normal University and the Ministry of Education (MOE), Taiwan. J.-S.Y. acknowledges support from the National Science and Technology Council (NSTC), Taiwan, under Grant No. NSTC 113-2112-M-003-015, and from TG 3.2 of NCTS at NTU. Y.-R.C thanks the support from National Science and Technology Council (NSTC), grant No. NSTC 114-2635-M-003-001-MY3.

## DATA AVAILABILITY STATEMENT

The data that support the findings of this study are available from the corresponding author upon reasonable request.

## APPENDIX A: DERIVIATION FOR THE LOW-ENERGY EFFECTIVE MODEL

This section provides a detailed derivation of the low-energy Hamiltonian near the $K$ point. We first obtain the four zero-energy eigenstates at $K$, and then project the momentum-dependent and Rashba terms onto this zero-energy subspace to construct an effective low-energy Hamiltonian.

The spin-independent Hamiltonian is given by

$$H_0 = \sum_s \sum_{m=1}^{N} \left( v_m c^\dagger_{m,A,s} c_{m,B,s} + w c^\dagger_{m,B,s} c_{m+1,A,s} \right) + \text{h.c.}, \tag{A1}$$

where $v_m = t_0(1 + e^{-(-1)^m ik})$ and $w = t_0$. Here, $m$ labels the zigzag lines and $s$ denotes the spin degree of freedom. Solving for the zero-energy modes at the $K$ point, the four zero-energy states can be chosen to be sublattice- and spin-polarized states $|A_0, \uparrow\rangle$, $|A_0, \downarrow\rangle$, $|B_0, \uparrow\rangle$, and $|B_0, \downarrow\rangle$. Using the ansatz $|A_0, s\rangle = \sum_m a_m |m, A, s\rangle$, the zero-energy state localized on the $A$ sublattice can be written as

$$|A_0, s\rangle = \frac{1}{\sqrt{N}} \sum_{j=1}^{n} (|2j-1, A, s\rangle + \omega |2j, A, s\rangle), \tag{A2}$$

Similarly, for the $B$ sublattice,

$$|B_0, s\rangle = \frac{1}{\sqrt{N}} \sum_{j=1}^{n} (|2j-1, B, s\rangle + \omega^2 |2j, B, s\rangle), \tag{A3}$$

where $\omega = e^{i2\pi/3}$. We then expand the Hamiltonian around the $K$ point by $q$ where $k = K + q$, $|q| \ll 1$. The matrix element of the spin-independent Hamiltonian between the two zero-energy sublattice states is

$$g(q) = \langle A_0, s | H_0(K+q) | B_0, s \rangle. \tag{A4}$$

Expanding $H_0(K+q)$ to linear order in $q$, the leading contribution is

$$g(q) = v_F \omega^2 q + O(q^2), \tag{A5}$$

where $v_F = \sqrt{3} t_0 / 2$.

We then project the Rashba Hamiltonian onto the low-energy subspace. Neglecting terms of order $\lambda_R q$, the Rashba spin-orbit coupling gives rise to two spin-dependent hopping channels,

$$X = \langle A_0, \uparrow | H_R(K) | B_0, \downarrow \rangle, \tag{A6}$$

$$Y = \langle A_0, \downarrow | H_R(K) | B_0, \uparrow \rangle. \tag{A7}$$

Each channel receives contributions from two types of RSOC bonds. The first type corresponds to intra-zigzag-line coupling and is denoted by $\xi$, while the second corresponds to inter-zigzag-line coupling and is denoted by $\eta$. We denote the numbers of these two types of bonds within the Rashba region by $L_\xi$ and $L_\eta$, respectively. Summing over all $\xi$-type bonds, their contributions to the two channels are

$$X_\xi = L_\xi \frac{\lambda_R}{N} \omega^2, \qquad Y_\xi = L_\xi \frac{2\lambda_R}{N} \omega^2. \tag{A8}$$

Similarly, summing over all $\eta$-type bonds gives

$$X_\eta = L_\eta \frac{\lambda_R}{N} \omega^2, \qquad Y_\eta = -L_\eta \frac{\lambda_R}{N} \omega^2. \tag{A9}$$

The resulting four-by-four effective Hamiltonian can be written as

$$H_{\text{eff}} = v_F q \tau_x \sigma_0 + \alpha \tau_x \sigma_x - \beta \tau_y \sigma_y, \tag{A10}$$

where $\alpha = \frac{3\lambda_R}{2N} L_\xi$, $\beta = \frac{\lambda_R}{2N} (L_\xi + 2L_\eta)$. $\tau$ and $\sigma$ denote the Pauli matrices acting on the sublattice and spin degrees of freedom, respectively. The four energy bands of the effective Hamiltonian are then be given by

$$E_{\mu,\nu}(q) = \mu\alpha + \nu \sqrt{v_F^2 q^2 + \beta^2}, \tag{A11}$$

where $\mu, \nu = \pm 1$. The two bands closet to the Fermi level are

$$E_\pm(q) = \pm \left[ \sqrt{v_F^2 q^2 + \beta^2} - \alpha \right]. \tag{A12}$$

Therefore, the imbalance between the numbers of the two types of RSOC bonds, reflected in the relative magnitudes of $\alpha$ and $\beta$, determines the number of zero-energy solutions. For $L_\xi - L_\eta = 1$, corresponding to the zigzag–zigzag configuration, one has $\alpha > \beta$, and the zero-energy condition yields two solutions,

$$q_\pm = \pm \frac{\sqrt{\alpha^2 - \beta^2}}{v_F}. \tag{A13}$$

Accordingly, the separation between the two band-crossing points, $\Delta K_D$, is proportional to the RSOC strength $\lambda_R$,

$$\Delta K_D = \frac{2\lambda_R}{N v_F} \sqrt{3M - 1}, \tag{A14}$$

where $M$ denotes the size of the RSOC region.

When $L_\xi = L_\eta$, corresponding to the zigzag–bearded configuration, one has $\alpha = \beta$. In this case, the two lowest-energy bands exhibit a quadratic dispersion near $q = 0$. For small momentum $v|q|/\alpha \ll 1$, the lowest energy bands can be approximated as

$$E_\pm(q) \cong \pm \frac{N v_F^2}{3\lambda_R M} q^2, \tag{A15}$$

Therefore, increasing $\lambda_R$ reduces the curvature of the bands near zero energy, leading to a flatter dispersion around the quadratic band-touching point. Correspondingly, the low-energy density of states is enhanced as $\lambda_R$ increases.

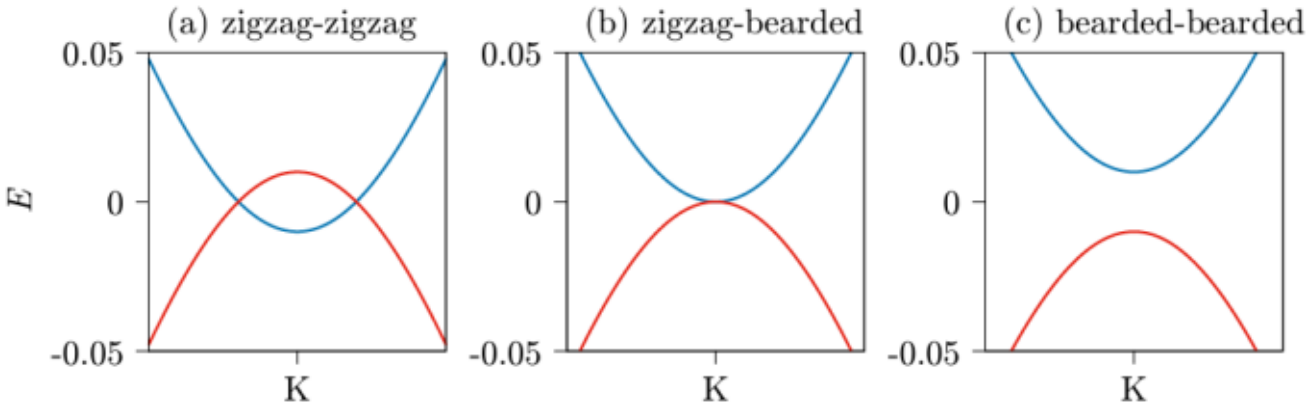

FIG. A1. Band structure in the frontier zone near $E_F$ for (a) zigzag-zigzag, (b) zigzag-bearded and (c) bearded-

bearded heterogeneous $(15,15)$ CNT from low-energy model. The RSOC strength is $\lambda_R = 0.3t_0$. The energy is scaled with $t_0$ and $M = 15$. is used so that the pristine panel and the RSOC panel divide the tube into almost equal halves.

For the bearded–bearded configuration, $L_\xi - L_\eta = -1$, giving $\alpha < \beta$. Consequently, the two lowest-energy bands no longer have zero-energy solutions, and a finite band gap opens at $q = 0$. The gap is given by

$$\Delta E_{\text{gap}} = \frac{2\lambda_R}{N}, \tag{A16}$$

which increases linearly with the RSOC strength $\lambda_R$. Therefore, the imbalance between the two types of RSOC bonds, representing different borderline configuration, directly determines whether the low-energy spectrum exhibits two zero-energy crossings, a quadratic band touching, or a finite energy gap.

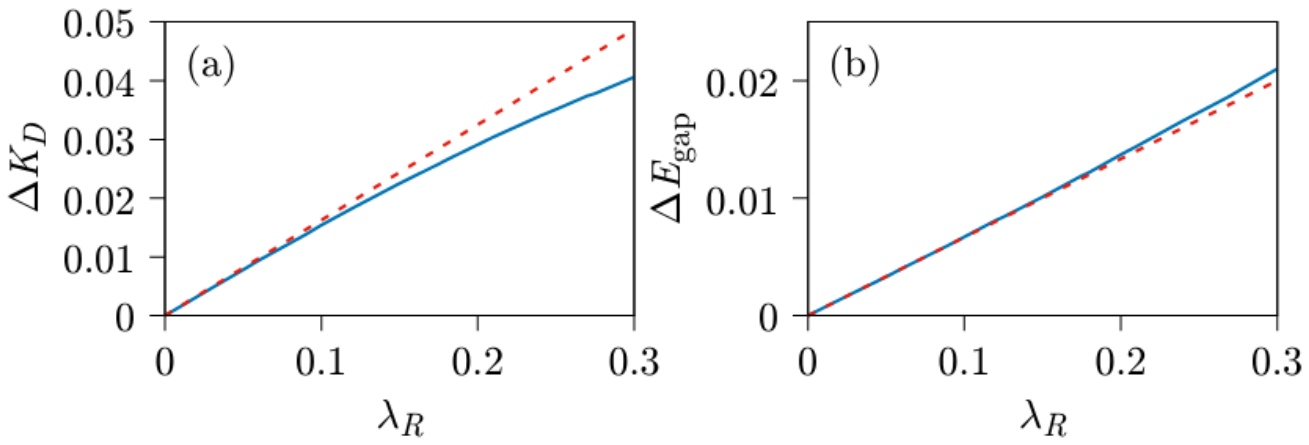

FIG. A2. Comparison between the result from lattice model (solid line) and from low-energy model (dashed line) as a function of the RSOC strength $\lambda_R$. Left: separation between the two band-crossing points, $\Delta K_D$, for the zigzag–zigzag configuration. Right: band gap $\Delta E_{\text{gap}}$ for the bearded–bearded configuration.

## APPENDIX B: GREEN'S FUNCTION METHOD

For each boundary type in the article, the distinct band feature is meant to give distinct electronic transport properties. We adopt the Green's function method to derive the zero-bias transmission for each type [30]: The infinite and periodic CNT is divided into is three parts, namely the left lead (L), the device (D), and the right lead (R). According to the need of observation, one could use one to several connected unit cells (armchair rings) as the device.The left (right) lead is a semi-infinite armchair CNT coming all the way from $z \to \infty$ $(z \to -\infty)$ to meet the device.

The surface Green's functions of both leads should be prepared iteratively via the formula

$$g_{s,L}(E) = \left[\alpha_L - \beta_L g_{s,L}(E)\beta_L^\dagger\right]^{-1}, \tag{B1}$$

$$g_{s,R}(E) = \left[\alpha_R - \beta_R g_{s,R}(E)\beta_R^\dagger\right]^{-1}, \tag{B2}$$

before we calculate the effective Green's function in the subspace of the device

$$G_{\text{eff}}(E) = \frac{1}{E + i\eta - H_D - \Sigma_L(E) - \Sigma_R(E)} \tag{B3}$$

Note that $\alpha = (E + i\eta - h)$ and $h$ is the Hamiltonian for a single unit cell, and $\beta$ the matrix coupling two neighboring cells, $H_D$ the Hamiltonian of the device, and

$$\Sigma_{L(R)}(E) = \beta_{L(R)} g_{s,L(R)}(E)\beta_{L(R)}^\dagger \tag{B4}$$

the self-energy from the left (right) lead.

## APPENDIX C: SIZE EFFECT OF SPIN CONDUCTANCE

In the conductance calculation, the finite size of the device affects the energies of the conductance peaks. Owing to the finite-size effect, the projected energy spectrum becomes discrete, leading to discrete conductance peaks at specific energies. For the three boundary configurations, the conductance peaks exhibit different size-dependent response. For the zigzag–zigzag and zigzag–bearded configurations, the energy spacing between the two lowest-energy conductance peaks decreases as the device size increases, consistent with the gapless nature of the corresponding infinite nanotubes. In contrast, for the bearded–bearded configuration, the energy spacing between the two lowest-energy conductance peaks approaches a finite value as the device size increases, reflecting the gapped nature of the corresponding infinite heterogeneous nanotube. As shown in Fig. C1, this saturated value approaches the band gap of the infinite bearded–bearded nanotube.

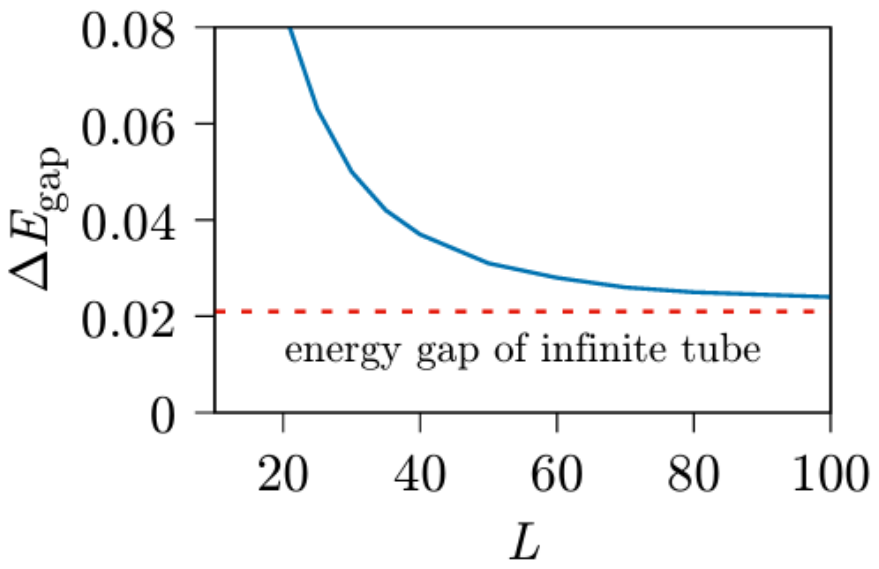

FIG. C1. Device-size dependence of the energy spacing $\Delta E_{\text{gap}}$ between the two conductance peaks closest to the Fermi level for bearded-bearded configuration. $L$ represents the number of unit cells the device contains. The red dash line indicates the energy gap $0.021t_0$ for the bearded-bearded type heterogeneous $(15,15)$ CNT, with $\lambda_R = 0.3t_0$.